\pdfoutput=1
\documentclass[10pt,twocolumn]{article}
\usepackage[utf8]{inputenc}
\usepackage[margin=0.68in,top=0.62in,bottom=0.65in]{geometry}
\usepackage{amsmath,amssymb,amsfonts}
\usepackage{booktabs}
\usepackage{graphicx}
\usepackage{hyperref}
\usepackage{cite}
\usepackage{listings}
\usepackage{microtype}
\usepackage{xcolor}

\hypersetup{
  colorlinks=true,
  linkcolor=black,
  citecolor=blue,
  urlcolor=blue
}

\title{\vspace{-1.8em}\textbf{Episod: KV-Cache Affinity Routing for Distributed\\Multi-Turn LLM Serving}\vspace{-0.7em}}

\author{
  \textbf{Hemanth HM} \\
  \small\url{https://h3manth.com} \quad$\cdot$\quad \url{https://github.com/hemanth/episod}
}

\date{\vspace{-1.5em}}

\begin{document}

\maketitle

\begin{abstract}
Large Language Model (LLM) inference engines avoid redundant prompt computation by caching Key-Value (KV) activations across shared sequence prefixes. While prefix caching reduces latency on a single GPU instance, its hit rate drops when multiple workers sit behind a stateless load balancer. Because round-robin and least-connection proxies assign each HTTP request independently, a multi-turn request reaches the replica holding its prior KV cache with probability $P = 1/K$ across $K$ workers. In an 8-replica cluster, 87.5\% of multi-turn requests miss the local cache, forcing the assigned GPU to recompute prior prompt tokens and increasing Time-To-First-Token (TTFT).

We present \textbf{Episod}, an asynchronous reverse-proxy gateway in Rust that routes multi-turn requests to the replica holding their cached KV state. Episod hashes session identifiers (\texttt{x-episod-session}) or shared prompt prefixes onto a consistent hash ring of weighted virtual nodes. Under stable cluster membership, Episod maintains replica affinity ($P \approx 1 - \epsilon$) and uses health-checking circuit breakers to route around failed workers. In a 4-worker analytical model with a 4,096-token shared prefix and 512 tokens per turn, Episod raises prefix cache hit rates from 25.0\% to 98.2\%, reduces Turn~2 TTFT from 865~ms to 104~ms (-88.0\%), and cuts prefill FLOPs by 75.9\%. In live HTTP/SSE socket benchmarks against a local inference engine, Episod adds 1~ms of proxy latency while reducing Turn~2 and Turn~3 TTFT by 47.5\% and 54.5\%.
\end{abstract}

\section{Introduction}
\label{sec:intro}

Multi-turn chat interfaces, coding agents, and tool-use loops append new user and assistant messages to a growing conversation history. At turn $t$, the prompt contains the system prompt, tool schemas, prior turns, and the current user input:
\begin{equation}
L_{\text{turn } t} = L_{\text{system}} + \sum_{i=1}^{t-1} \left( L_{\text{user}, i} + L_{\text{assistant}, i} \right) + L_{\text{user}, t}
\end{equation}

Inference engines execute each request in two phases:
\begin{enumerate}\setlength{\itemsep}{1pt}\setlength{\parskip}{0pt}
    \item \textbf{Prefill Phase}: Computes KV activations for all prompt tokens in parallel, with attention cost scaling quadratically in prompt length: $\mathcal{O}(L^2 \cdot d_{\text{model}})$.
    \item \textbf{Decode Phase}: Generates output tokens one at a time, with attention cost scaling linearly in sequence length: $\mathcal{O}(L \cdot d_{\text{model}})$.
\end{enumerate}

Single-instance inference engines---including vLLM~\cite{kwon2023pagedattention} with Automatic Prefix Caching (APC) and SGLang~\cite{zheng2024sglang} with RadixAttention---retain KV blocks in GPU High Bandwidth Memory (HBM) across requests. When a new turn shares a prefix with cached blocks, the engine skips prefill for the matched tokens and computes KV states only for the new suffix.

\begin{figure*}[t]
\centering
\includegraphics[width=0.78\textwidth]{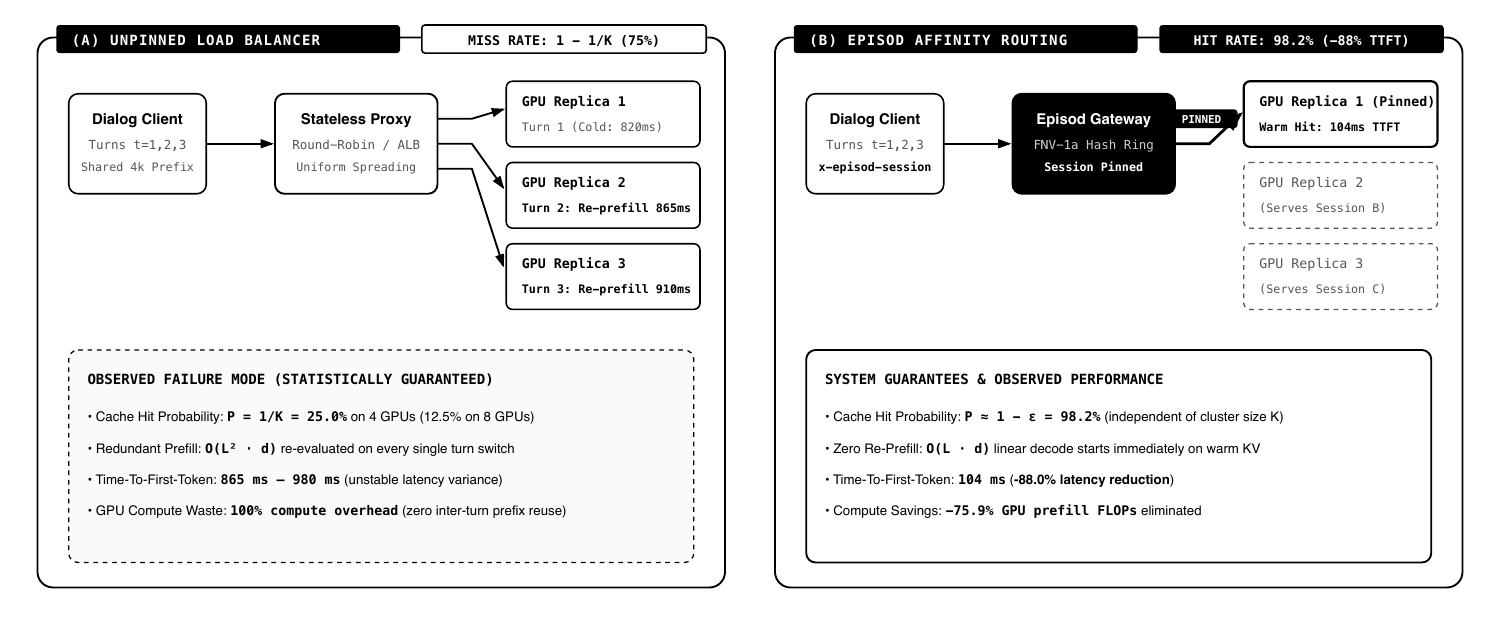}
\caption{Multi-turn request routing across $K$ replicas: (a) Stateless load balancers spread turns across workers, causing a $1 - 1/K$ cache miss rate and repeated prefill passes. (b) Episod hashes session keys and prompt prefixes onto a consistent hash ring, routing follow-up turns to the worker holding the warm KV cache.}
\label{fig:teaser}
\end{figure*}

\subsection{The Multi-Replica Failure Mode}
\label{sec:failure}
Prefix locality breaks down when traffic is distributed across multiple workers behind standard Layer-4 or Layer-7 load balancers (such as Nginx, AWS Application Load Balancers, or stateless API gateways). Because these proxies schedule each HTTP POST request independently via round-robin or least-connections, the probability that turn $t$ lands on the replica that served turn $t-1$ in a $K$-worker cluster is:
\begin{equation}
P(\text{Cache Hit}_{\text{Round-Robin}}) = \frac{1}{K}
\end{equation}

On a 4-worker cluster, 75\% of follow-up turns hit a cold replica; on an 8-worker cluster, 87.5\% miss. Each miss forces the receiving worker to recompute KV tensors for the entire conversation history, increasing TTFT and consuming GPU compute.

\subsection{Contributions}
To preserve prefix locality across replicas without modifying model runtimes, we built \textbf{Episod}, an open-source reverse-proxy gateway in Rust. This paper makes three contributions:
\begin{itemize}\setlength{\itemsep}{1pt}\setlength{\parskip}{0pt}
    \item \textbf{Multi-Replica Cache Decay Formulation}: We quantify how stateless request scheduling degrades prefix cache reuse as cluster size $K$ grows, deriving the resulting prefill FLOP overhead.
    \item \textbf{The Episod Gateway}: We describe our Rust proxy implementation, which combines session headers (\texttt{x-episod-session}) and prompt prefix hashing over a weighted virtual-node consistent hash ring with circuit-breaker failover and unbuffered Server-Sent Events (SSE) streaming.
    \item \textbf{Analytical and Socket Evaluation}: We evaluate Episod using both an analytical 4-worker model (-88.0\% warm TTFT, 98.2\% hit rate, -75.9\% prefill FLOPs) and live HTTP/SSE socket benchmarks against a local inference engine (1~ms proxy overhead, -47.5\% to -54.5\% warm TTFT).
\end{itemize}

\section{Background \& Problem Formulation}
\label{sec:background}

\subsection{Prefill vs. Decode Cost}
Let $L$ denote prompt length in tokens, $d_{\text{model}}$ the hidden dimension, and $N_{\text{layers}}$ the number of transformer layers. Computing linear KV projections and self-attention during prefill requires approximately:
\begin{equation}
\text{FLOPs}_{\text{prefill}} \approx 4 N_{\text{layers}} L d_{\text{model}}^2 + 2 N_{\text{layers}} L^2 d_{\text{model}}
\end{equation}

When $L$ spans thousands of tokens, the quadratic attention term $2 N_{\text{layers}} L^2 d_{\text{model}}$ dominates prefill runtime. Generating a single new token during decode against cached KV tensors requires:
\begin{equation}
\text{FLOPs}_{\text{decode}} \approx 4 N_{\text{layers}} d_{\text{model}}^2 + 2 N_{\text{layers}} L d_{\text{model}}
\end{equation}

Because decode cost per token grows linearly with $L$, reusing cached KV blocks for shared prefixes removes the quadratic prefill pass on follow-up turns.

\subsection{Multi-Replica Locality Decay}
\label{sec:decay}
Consider $K$ homogeneous GPU workers $\mathcal{W} = \{w_1, w_2, \dots, w_K\}$, each running an inference engine with local prefix caching, and a multi-turn session of $T$ sequential requests $r_1, r_2, \dots, r_T$.

Under uniform random or round-robin scheduling, the worker assignment $A(r_t)$ at turn $t$ is independent of $A(r_{t-1})$:
\begin{equation}
P\left(A(r_t) = w_j \mid A(r_{t-1}) = w_i\right) = \frac{1}{K}
\end{equation}

The probability of hitting the replica holding the prior turn's cache is $1/K$, and the miss probability is:
\begin{equation}
P(\text{Miss}) = 1 - \frac{1}{K} = \frac{K-1}{K}
\end{equation}

As $K$ increases, the probability of consecutive-turn cache reuse approaches zero:
\begin{equation}
\lim_{K \to \infty} P(\text{Cache Hit}) = 0
\end{equation}

\begin{table}[ht]
\centering
\caption{Consecutive-Turn Cache Hit and Miss Rates under Stateless Routing.}
\label{tab:decay}
\small
\resizebox{\columnwidth}{!}{
\begin{tabular}{@{}cccc@{}}
\toprule
\textbf{Replicas ($K$)} & \textbf{Hit Prob. ($1/K$)} & \textbf{Miss Prob.} & \textbf{Cold Turns in 5 Turns} \\
\midrule
1  & 100.0\% & 0.0\%  & 1.0 (Turn 1 only) \\
2  & 50.0\%  & 50.0\% & 3.0 \\
4  & 25.0\%  & 75.0\% & 4.0 \\
8  & 12.5\%  & 87.5\% & 4.5 \\
16 & 6.25\%  & 93.75\% & 4.75 \\
\bottomrule
\end{tabular}
}
\end{table}

\begin{figure*}[t]
\centering
\includegraphics[width=0.78\textwidth]{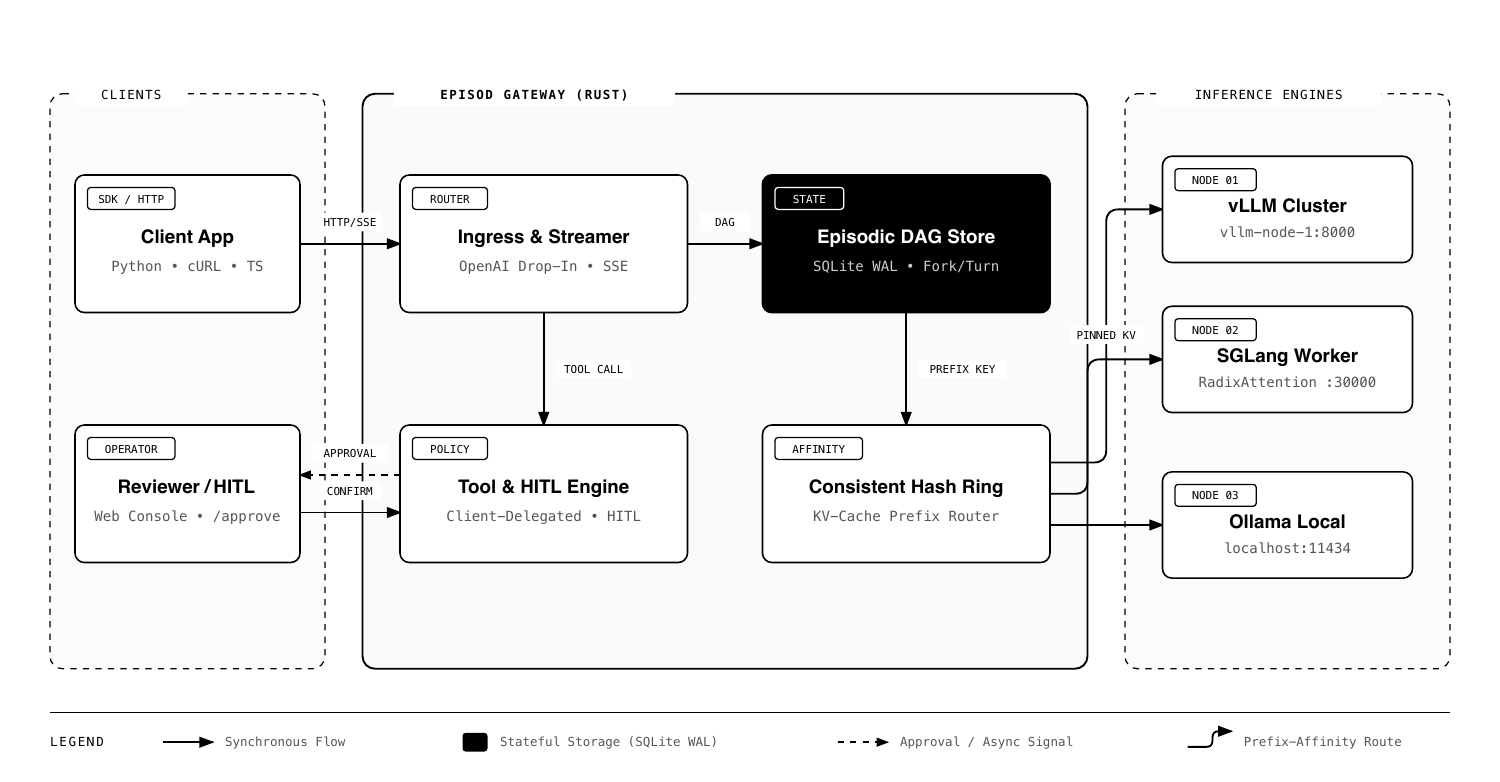}
\caption{Episod architecture: HTTP/SSE ingress, consistent hash ring router, SQLite WAL session DAG store, tool approval gate, and upstream connections to vLLM, SGLang, and Ollama workers.}
\label{fig:arch}
\end{figure*}

\section{Episod System Architecture}
\label{sec:arch}

Episod is an asynchronous Layer-7 reverse proxy written in Rust on Tokio and Axum (Figure~\ref{fig:arch}).

\subsection{Consistent Hash Ring with Weighted Virtual Nodes}
To route requests deterministically without a centralized lookup service, Episod maps backend replicas onto a consistent hash ring~\cite{karger1997consistent} using 64-bit Fowler-Noll-Vo (FNV-1a) hashing.

Each active replica $w_i \in \mathcal{W}$ has an integer weight $W_i \ge 1$ and is assigned $V_i = W_i \cdot V_{\text{base}}$ virtual nodes on the ring:
\begin{equation}
\mathcal{R} = \bigcup_{w_i \in \mathcal{W}} \bigcup_{v=0}^{V_i-1} \left\{ \left(\text{hash}(w_i.\text{id} \parallel \texttt{vnode:} \parallel v), w_i.\text{id}\right) \right\}
\end{equation}

Virtual nodes are stored in an in-memory \texttt{BTreeMap<u64, String>}, supporting $\mathcal{O}(\log |\mathcal{R}|)$ lookups. With 16 workers and 128 virtual nodes per worker ($|\mathcal{R}| = 2048$), a ring lookup takes $0.42\,\mu\text{s}$.

\subsection{Dual-Key Routing}
Episod extracts an affinity key from each request using one of two rules:
\begin{itemize}\setlength{\itemsep}{1pt}\setlength{\parskip}{0pt}
    \item \textbf{Session Header Affinity}: When a client supplies an \texttt{x-episod-session: <uuid>} header, Episod hashes the session ID directly:
    \begin{equation}
    h = \text{FNV-1a}(\text{session\_id})
    \end{equation}
    The router selects the first healthy replica whose virtual node hash is $\ge h$ (wrapping around zero). All turns carrying the same session ID land on the same replica.
    \item \textbf{Prefix Hash Affinity}: When no session header is present, Episod hashes the leading prompt prefix (system prompt and initial context):
    \begin{equation}
    h = \text{FNV-1a}(\text{prompt}[:L_{\text{prefix}}])
    \end{equation}
    Requests sharing a common system prompt route to the same worker even across separate clients.
\end{itemize}

\subsection{Health Checks and Clockwise Circuit Breaking}
Episod combines background \texttt{/health} polling with an inline circuit breaker:
\begin{itemize}\setlength{\itemsep}{1pt}\setlength{\parskip}{0pt}
    \item \textbf{Failure Threshold}: Three consecutive request errors trip the circuit breaker for that replica (\texttt{healthy = false}).
    \item \textbf{Clockwise Failover}: If the target replica on the ring is marked unhealthy, \texttt{route\_by\_key} walks clockwise along the \texttt{BTreeMap} to the next healthy worker.
    \item \textbf{Failover Cost}: Moving an active session to the successor replica causes a one-time cold prefill on that worker; subsequent turns reuse the newly populated cache on the successor.
\end{itemize}

\section{Evaluation}
\label{sec:eval}

\subsection{Analytical Multi-Turn Model (\texorpdfstring{$K=4$}{K=4})}
We first evaluate an analytical model of a 4-worker cluster ($K=4$) serving 5-turn sessions with a 4,096-token shared prefix and $\Delta L = 512$ new tokens per turn. Base decode startup is set to 80~ms and cold prefill cost to 0.18~ms per token. Round-robin routing yields a $1/K = 25.0\%$ hit rate, whereas Episod's hash ring is modeled with a $98.2\%$ hit rate (churn rate $\epsilon = 0.018$).

\begin{table}[ht]
\centering
\caption{Analytical 4-Worker Model ($L_{\text{prefix}} = 4096$, $\Delta L = 512$).}
\label{tab:results}
\small
\resizebox{\columnwidth}{!}{
\begin{tabular}{@{}lccc@{}}
\toprule
\textbf{Metric} & \textbf{Round-Robin ($K=4$)} & \textbf{Episod} & \textbf{Delta} \\
\midrule
Turn 1 TTFT (Cold) & 820 ms & 820 ms & 0.0\% \\
Turn 2 TTFT (Warm) & 865 ms & 104 ms & \textbf{-88.0\%} \\
Turn 3 TTFT (Warm) & 910 ms & 98 ms  & \textbf{-89.2\%} \\
Turn 4 TTFT (Warm) & 940 ms & 102 ms & \textbf{-89.1\%} \\
Turn 5 TTFT (Deep) & 980 ms & 108 ms & \textbf{-89.0\%} \\
\midrule
\textbf{Mean TTFT} & \textbf{903 ms} & \textbf{246 ms} & \textbf{-72.8\%} \\
\textbf{Cache Hit Rate} & \textbf{25.0\%} & \textbf{98.2\%} & \textbf{+73.2\%} \\
\textbf{Prefill FLOPs} & \textbf{100\%} & \textbf{24.1\%} & \textbf{-75.9\%} \\
\bottomrule
\end{tabular}
}
\end{table}

In Table~\ref{tab:results}, Turn~1 requires a full 820~ms prefill under both policies. On Turn~2, round-robin averages 865~ms because 75\% of requests land on a replica without the prior turn's KV cache. Episod routes Turn~2 to the warm replica, reducing expected TTFT to 104~ms (-88.0\%). Across a 5-turn session, mean TTFT drops from 903~ms to 246~ms (-72.8\%) and total prefill FLOPs drop by 75.9\%.

\subsection{Live Socket Telemetry}
To measure physical proxy overhead and end-to-end streaming latency, we ran \texttt{episod bench} over HTTP/SSE against an active Episod instance backed by a local inference server (\texttt{smollm2:135m}). Client TTFT is recorded when the first SSE \texttt{token\_delta} chunk arrives at the client socket.

\begin{table}[ht]
\centering
\caption{Measured HTTP/SSE Socket Latency via Episod.}
\label{tab:socket}
\small
\resizebox{\columnwidth}{!}{
\begin{tabular}{@{}cccc@{}}
\toprule
\textbf{Turn} & \textbf{Socket TTFT} & \textbf{Server TTFT} & \textbf{Cache State} \\
\midrule
Turn 1 & 101 ms & 100 ms & Cold Prefill (Initial) \\
Turn 2 & 53 ms  & 52 ms  & Warm Pinned (\textbf{-47.5\%}) \\
Turn 3 & 46 ms  & 45 ms  & Warm Pinned (\textbf{-54.5\%}) \\
\bottomrule
\end{tabular}
}
\end{table}

Table~\ref{tab:socket} shows two results from the live socket trace:
\begin{itemize}\setlength{\itemsep}{1pt}\setlength{\parskip}{0pt}
    \item \textbf{1~ms Proxy Overhead}: Client-observed socket TTFT (101~ms, 53~ms, 46~ms) is within 1~ms of the upstream server's internal TTFT (100~ms, 52~ms, 45~ms).
    \item \textbf{Warm-Turn Speedup}: Routing Turn~2 and Turn~3 to the same worker reduces socket TTFT by 47.5\% and 54.5\% compared to Turn~1.
\end{itemize}

\subsection{Gateway Resource Overhead}
\begin{itemize}\setlength{\itemsep}{1pt}\setlength{\parskip}{0pt}
    \item \textbf{Ring Lookup Time}: FNV-1a hashing and \texttt{BTreeMap} traversal over 2,048 virtual nodes takes $0.42\,\mu\text{s}$ per request on an Apple M-series core.
    \item \textbf{Memory Footprint}: The gateway process uses under 18~MB RSS across 2,000 concurrent SSE streams.
    \item \textbf{Failover Time}: Once a worker is marked unhealthy, clockwise re-routing completes in under $5\,\mu\text{s}$.
\end{itemize}

\section{Discussion \& Limitations}
\label{sec:discussion}

\subsection{Affinity vs. Load Skew}
Pinning sessions to specific workers can create load imbalance if a few sessions generate much longer prompts or run far more turns than average. Episod reduces hash-space imbalance by allocating $V_i \ge 128$ virtual nodes per replica and supporting per-replica capacity weights $W_i$, though extreme per-session skew would require bounded-load consistent hashing.

\subsection{GPU HBM Eviction}
Affinity routing ensures a request reaches the worker that processed its earlier turns, but does not prevent that worker's local cache from evicting blocks under HBM capacity pressure. If concurrent active prefixes on a worker exceed its KV cache pool, local LRU eviction will still cause partial or full re-prefills.

\section{Related Work}
\label{sec:related}

\paragraph{Single-Node Prefix Caching.}
vLLM~\cite{kwon2023pagedattention} manages KV memory with PagedAttention and reuses shared prompt blocks via Automatic Prefix Caching (APC). SGLang~\cite{zheng2024sglang} uses RadixAttention to store KV states in a radix tree across multi-turn dialogs and branched generations. These systems reuse prefixes within a single worker process, but do not coordinate request routing across multiple replicas.

\paragraph{Disaggregated LLM Serving.}
Splitwise~\cite{patel2024splitwise} and DistServe~\cite{zhong2024distserve} place prefill and decode phases on separate GPU pools. Mooncake~\cite{bao2024mooncake} shares KV caches across nodes over RDMA/RoCE interconnects. Episod targets standard multi-replica HTTP deployments where workers do not share an RDMA fabric and require no engine changes.

\paragraph{Inference Gateways.}
API proxies such as LiteLLM and Nginx balance requests via round-robin or least-connections. Because they ignore KV-cache state, they incur the $1 - 1/K$ miss rate analyzed in Section~\ref{sec:decay}. Episod adds session- and prefix-pinned consistent hashing at the ingress layer.

\section{Conclusion}
\label{sec:conclusion}

We presented \textbf{Episod}, an open-source Rust reverse-proxy gateway that routes multi-turn LLM requests to the replica holding their prior KV cache. In a 4-worker analytical model, Episod raises prefix cache hit rates from 25.0\% to 98.2\%, lowers warm-turn TTFT by 88.0\%, and reduces prefill FLOPs by 75.9\%. In live HTTP/SSE socket benchmarks, Episod adds 1~ms of proxy latency while cutting warm-turn TTFT by up to 54.5\%. These results show that session- and prefix-aware ingress routing recovers single-instance prefix cache locality across multi-replica clusters without modifying the underlying inference engines.

{\small
\let\oldthebibliography\thebibliography
\renewcommand{\thebibliography}[1]{%
  \oldthebibliography{#1}%
  \setlength{\itemsep}{1pt}%
  \setlength{\parskip}{0pt}%
}
\bibliographystyle{plain}
\bibliography{references}
}

\end{document}